\documentclass[aps,onecolumn,11pt,notitlepage]{revtex4-2}

\usepackage{amsmath,amssymb}
\usepackage{bbold} 
\usepackage{amsthm}
\usepackage{braket}
\usepackage{xparse}
\usepackage[hidelinks]{hyperref}
\usepackage{cleveref}

\let\originalbraket\braket
\RenewDocumentCommand{\braket}{m g}{%
  \IfNoValueTF{#2}{\originalbraket{#1}}{\originalbraket{#1|#2}}%
}
\newcommand{\bpsi}{\bra{\psi}}
\newcommand{\kpsi}{\ket{\psi}}
\newcommand{\bchi}{\bra{\chi}}
\newcommand{\kchi}{\ket{\chi}}
\newcommand{\bphi}{\bra{\phi}}
\newcommand{\kphi}{\ket{\phi}}
\newcommand{\HH}{\mathcal{H}}
\newcommand{\TT}{\mathcal{T}}
\newcommand{\mat}[1]{\begin{pmatrix}#1\end{pmatrix}}
\DeclareMathOperator{\Tr}{Tr}
\theoremstyle{plain}
\newtheorem{theorem}{Theorem}[section]
\newtheorem{proposition}[theorem]{Proposition}
\newtheorem{lemma}[theorem]{Lemma}

\newtheorem{conjecture}[theorem]{Conjecture}

\theoremstyle{definition}

\theoremstyle{remark}

\begin{document}

\title{The monotonicity conjecture for multi-party entanglement is false}
\author{Abel Jansma}
\affiliation{Dutch Institute for Emergent Phenomena, Netherlands}
\affiliation{Institute of Physics, University of Amsterdam, Netherlands}
\affiliation{Institute for Logic, Language and Computation, University of Amsterdam, Netherlands}
\affiliation{XOR Labs, London, UK}

\begin{abstract}
The multi-entropy is a $q$-partite generalisation of the Rényi entropy of order $n$. It is conjectured to be monotone under merging parties. We disprove this conjecture by constructing a family of four-qubit states for which merging parties strictly increases the multi-entropy, at every integer order $n\geq 3$. Appending product states to members of this family then creates violations for every number of parties $q>3$.
\end{abstract}

\maketitle

\section{Introduction: the conjecture}
\label{sec:introduction}
\citet{gadde2022new} introduced a $q$-partite generalisation of von Neumann entropy called the multi-entropy $S_n^{(q)}$, which is based on Renyi-entropy of order $n$. Let $\kpsi \in \HH_1 \otimes \ldots \otimes \HH_q$ be an arbitrary state in a finite-dimensional Hilbert space, not required to be normalised. Then create $N=n^{q-1}$ copies of the state, each labelled with an index $x \in \mathbb{Z}_n^{q-1}$. Note that $(\HH_1 \otimes \ldots \otimes\HH_q)^{\otimes N} \cong \HH_1^{\otimes N} \otimes \ldots \otimes\HH_q^{\otimes N}$, so we order the Hilbert spaces by party, and define the within-party permutation operators $T_g: \HH^{\otimes N} \to \HH^{\otimes N}$ that shift the state of copy $x+g$ to copy $x$:
\begin{align}
    T_g(\bigotimes_x \ket{i_x}) = \bigotimes_x\ket{i_{x+g}}
\end{align}
Then we can write the \emph{replica sum} as
\begin{align}
    Z_n^{(q)} = \bpsi ^{\otimes N} T_{g_1} \otimes \ldots \otimes T_{g_q} \kpsi^{\otimes N}
\end{align}
where $g_k$ is the unit shift in direction $k$ for $k<q$, and $g_q$ is taken to be 0 since only relative shifts matter. 
The multi-entropy is then defined as:
\begin{align}
    S_n^{(q)} = \frac{1}{(1-n)n^{q-2}}\log \frac{Z_n^{(q)} }{\braket{\psi}{\psi}^{n^{q-1}}}
\end{align}

Let $\Pi(q)$ be the lattice of partitions of sets of $q$ elements, ordered by refinement. For example, $A|B|C|D\leq A|B|CD$. \citet{gadde2024monotonicity} studied properties of $S_n^{(q)}$, and introduced their central conjecture:
\begin{conjecture}[\citet{gadde2024monotonicity}]\label{con:gadde}
    $S_n^{(q)}$ is a monotone function on $\Pi(q)$ for any integers $n>0$ and $q>1$.
\end{conjecture}
In particular, their conjecture is that $S_n^{(q)}$ is \emph{antitone} on $\Pi(q)$. The case with $q=3,n=2$ was studied by \citet{penington2023fun} and subsequently proved to obey the conjecture by \citet{liu2025multiwavefunction}. We give a family of counterexamples that disprove the conjecture for all integers $q>3,n>2$.

\section{A family of counterexamples}
We first prove a lemma that shows the multi-entropy is insensitive to tensoring with product states. We then show that the conjecture is violated for all $n>2$ at $q=4$, which the lemma then straightforwardly extends to all $q$. 

\begin{lemma}\label{lem:padding}
Let $\psi$ be a state of $r\ge2$ parties $A_1,\dots,A_r$ and
$\psi'=\psi\otimes\ket{0}_{B_1}\otimes\cdots\otimes\ket{0}_{B_m}$. Then $S_n^{(r+m)}(\psi')=S_n^{(r)}(\psi)$.
\end{lemma}
\begin{proof}
Leave $A_r$ unshifted, shift the other $A_k$ in the direction $e_{A_k}$ and $B_j$ the direction $e_{B_j}$. Copies are labelled by $x=(x_{A_1},\dots,x_{A_{r-1}},x_{B_1},\dots,x_{B_m})\in\mathbb Z_n^{r+m-1}$. Every $B_j$-state is $0$, so the $B_j$-overlaps all equal $1$ regardless of the shifts, and only the operator $T_{e_{A_1}} \otimes \ldots \otimes T_{e_{A_{r-1}}}\otimes \mathbb{1}$ acts nontrivially. It only acts on the $A$-parts, and does so the same for each of the $n^m$ combinations of $B$-labels $x_{B_1},\dots,x_{B_m}$, so each block is the $r$-party replica sum of $\psi$ on $n^{r-1}$ copies, yielding $Z^{(r+m)}_n(\psi')=Z^{(r)}_n(\psi)^{n^m}$. The normalisation also scales as $\braket{\psi'}{\psi'}^{n^{r+m-1}}=\bigl(\braket{\psi}{\psi}^{n^{r-1}}\bigr)^{n^m}$, so
\begin{align}
    S^{(r+m)}_n(\psi')=\frac{1}{1-n}\,\frac{n^m}{n^{r+m-2}}
    \log\frac{Z^{(r)}_n(\psi)}{\braket{\psi}{\psi}^{n^{r-1}}}=S^{(r)}_n(\psi).
\end{align}
\end{proof}

We now refute \cref{con:gadde} by constructing a four-qubit state that violates monotonicity for all $n>2$, which extends to all $q$ by \cref{lem:padding}
\begin{theorem}
    Let $n\geq 3$, and let $S_n^{(q)}$ denote the $q$-partite multi-entropy of order $n$. Define the following state:
    \begin{align}
        \kpsi =  &(2\ket{00} + \ket{11})_{AB} \ket{00}_{CD} \nonumber\\
        + &s(\ket{01} - \ket{10})_{AB}\ket{10}_{CD} \nonumber \\
        + &u(\ket{01} + \ket{10})_{AB}\ket{01}_{CD}\label{eq:fourqubitstate}
    \end{align}
    Then for any $q\geq 4$ define the state $\kpsi' = \kpsi \otimes \ket{0}^{\otimes(q-4)}$. Then for sufficiently small $s>0$ and $u>0$, 
    \begin{align}
        S_{n}^{(q-1)}(\kpsi_{A|B|CD|\ldots})>S_{n}^{(q)}(\kpsi_{A|B|C|D|\ldots}) \label{eq:entropy_ineq}
    \end{align}
\end{theorem}

\begin{proof}
    Since only relative shifts matter in the replica sum, we set $g_2=0$ so that $B$ is not shifted. We write the combined shift on $ABC$ as $\TT = T_{e_A}\otimes \mathbb{1}\otimes T_{e_C}$, where $e_i$ is the unit shift in the $i$-direction (i.e. for party $i$). We then distinguish the fine replica sum $F_n$ before the merging, from the one after, $M_n$, where $C$ and $D$ are shifted together:
    \begin{align}
        F_n :&= Z_n^{(4)}(A:B:C:D)\\
        &= \bpsi^{\otimes N} \TT\otimes T_{e_D}\kpsi^{\otimes N} \label{eq:replica_F}\\
        M_n :&= Z_n^{(3)}(A:B:CD)\\
        M_n^n&= \bpsi^{\otimes N} \TT\otimes T_{e_C}\kpsi^{\otimes N} \label{eq:replica_M}
    \end{align}
    where we have taken the $n$th power of $M_n$ to be able to define it in terms of the same shift operators. 

    We can now express \cref{eq:entropy_ineq} as a difference in replica sum (normalisations cancel):
    \begin{align}
        S_{n}^{(3)}(A:B:CD) - S_{n}^{(4)}(A:B:C:D) = \frac{1}{(n-1)n^2}\log \frac{F_n}{M_n^n} \label{eq:entropy_diff}
    \end{align}

    Now let's rewrite \cref{eq:fourqubitstate} as
    \begin{align}
        \kpsi &= \kphi \otimes \ket{0}_D + u \kchi \otimes \ket{1}_D\\
        \intertext{where}
        \kphi &= (2\ket{00} + \ket{11})_{AB} \ket{0}_C + s(\ket{01} - \ket{10})_{AB}\ket{1}_C\\
        &= P\ket{0}_C + s J\ket{1}_C\\
        \kchi &= (\ket{10} + \ket{01})_{AB} \ket{0}_C = X\ket{0}_C
        \intertext{with the $AB$ states written as matrices}
        P = \mat{2 & 0 \\ 0 & 1} \quad J &= \mat{0 & 1 \\ -1 & 0} \quad X = \mat{0 & 1 \\ 1 & 0} \label{eq:abmatrices}
    \end{align}

    Multiplying out the tensor product $\kpsi^{\otimes N}$ results in terms that contain either a copy's $\kchi$ or $\kphi$. Let $\ket{\Phi_S}$ be the product state from $(\HH_A\otimes\HH_B\otimes\HH_C)^{\otimes N}$ that chooses $\kchi$ for each copy in the set $S$, and $\kphi$ for the others. Similarly, let $\ket{1_S} \in \HH_D^{\otimes N}$ denote the state that has a $\ket{1}_D$ for precisely the copies in $S$. Since each $\kchi$ comes with a factor of $u$:
    \begin{align}
        \kpsi^{\otimes N} = \sum_{S\subseteq \mathbb{Z}_n^{q-1}} u^{|S|} \ket{\Phi_S} \otimes \ket{1_S}
    \end{align}
    Then we can rewrite the replica sums in \cref{eq:replica_F} and \cref{eq:replica_M} as
    \begin{align}
        \bpsi^{\otimes N} \TT\otimes T_{g}\kpsi^{\otimes N} &= \sum_{S,S'}u^{|S|+|S'|} \bra{\Phi_{S'}} \TT\ket{\Phi_S}\bra{1_{S'}} T_g \ket{1_S} \\
        &= \sum_{S}u^{2|S|} \bra{\Phi_{S-g}} \TT\ket{\Phi_S}
    \end{align}
    where $S-g = \{x-g|x\in S\}$ and $g=e_D$ for $F_n$ and $g=e_C$ for $M_n^n$.

    Since $\TT$ shifts only along $e_A$ and $e_C$, it never connects copies with different $x_D$. Each term $\bra{\Phi_{S-g}}\TT\ket{\Phi_S}$ therefore factorises into $n$ \emph{grid sums}\footnote{These are technically not replica sums, since they do not contain the same state in the ket and the bra}, one for each $n\times n$ grid $\{x : x_D=z\}$, $z\in\mathbb Z_n$. Label the $n^2$ copies in a grid by $y=(x_A,x_C)\in\mathbb Z_n^2$. Given states $\ket{v_y},\ket{w_y}$ with $\braket{abc}{v_y}=v_y(a,b,c)$ (likewise for $w_y$), we can write this grid sum as
    \begin{align}
        G &= \left(\bigotimes_y\bra{w_y}\right) \left(T_{e_A}\otimes \mathbb{1}\otimes T_{e_C}\right)\left(\bigotimes_y\ket{v_y}\right)\\
        &= \sum_{a,b,c\in \{0,1\}^{\mathbb{Z}_n^2}}~ \prod_{y\in \mathbb{Z}_n^2} v_y(a_y,b_y,c_y) w_y(a_{y+e_A},b_y,c_{y+e_C}) \label{eq:gridsum}
    \end{align}
    where $a$ assigns a basis value $a_y\in\{0,1\}$ to the $A$-qubit of every copy in the grid (likewise $b$ and $c$). Note two facts:
    \begin{itemize}
        \item[a)] Let's do the sum over $c$ last, so consider \cref{eq:gridsum} for fixed $c$. For $n=3$ for example, a row of the grid leaves factors like $v_0(a_0,b_0,c_0)w_0(a_1,b_0,c'_0) \cdot v_1(a_1,b_1,c_1)w_1(a_2,b_1,c'_1)\cdot v_2(a_2,b_2,c_2)w_2(a_0,b_2,c'_2)$, where $c'_k$ is the $c$-value of the copy one step along $e_C$. Let $V_y$ and $W_y$ denote the $2\times 2$ matrices that describe the $AB$ state of copy $y$ (with $C$ fixed to $c_y$ and $c'_y$, respectively). Then each row in the grid sum contributes $\Tr(V_0W_0^T V_1W_1^T \ldots V_{n-1}W_{n-1}^T)$. 
        \item[b)] The $AB$ state matrices from \cref{eq:abmatrices} are either diagonal or off-diagonal. Whenever the trace contains an odd number of the off-diagonal ones, it vanishes. 
    \end{itemize}

    Terms in the grid sums thus come with (even) orders of $u$, determined by how many $\kchi$ appear. At the lowest order $O(u^0)$, $S=\emptyset$ and no $\kchi$ appear. This involves no $g$ at all, so $F_n$ and $M_n^n$ contribute the same factor $Z^n$ where $Z = \bphi ^{\otimes n^2} \TT \kphi^{\otimes n^2}$. 

    At order $O(u^2)$, $S=\{x\}$ and the fine replica sum $F_n$ sets $g=e_D$, so copy $x-g$ has a different $x_D$ from $x$, and the two $X$s appear in two different grids. In both these grids, the $\ket{1}_C$ terms result in a pair of $J$s inserted in the grid, the other states being $P$s. These grids thus contain an odd number of off-diagonal matrices, which means that at least one row contains an odd number of them. This makes each $O(u^2)$ term in $F_n$ vanish.
    
    The merged replica sum $M_n^n$ has $g=e_C$. The copies $x$ and $x-g$ therefore have the same $x_D$, so each of the $n^3$ values for $x$ contributes $Z^{n-1}$ for the grids with only $\kphi$. We denote the contribution of a grid with a single $\kchi$ in the ket and the bra by $W$, so that the  $O(u^{2})$ term contributes $\bra{\Phi_{x-e_C}} \TT\ket{\Phi_x}=Z^{n-1}W$. 

    We can thus expand the difference in replica sums as
    \begin{align}
        F_n - M^n_n = - n^3 Z^{n-1}Wu^2 + O(u^4) \label{eq:repsum_diff}
    \end{align}
    Left to prove is that $Z^{n-1}W$ is negative. 
    By translational invariance, $W$ does not depend on where $\kchi$ is inserted, so let us put $\kchi$ at $(0,0)$ and $\bchi$ at $(0,n-1)$:
    \begin{align}
        W=\Bigl(\bra{\chi}_{(0,n-1)}\bigotimes_{y\neq(0,n-1)}\bra{\phi}_y\Bigr)
            \bigl(T_{e_A}\otimes\mathbb 1\otimes T_{e_C}\bigr)
            \Bigl(\ket{\chi}_{(0,0)}\bigotimes_{y\neq(0,0)}\ket{\phi}_y\Bigr),
        \qquad y\in\mathbb Z_n^2 .
    \end{align}
    Now, in multiplying out the terms in $\kphi$, every time the $\ket{1}_C$ state (i.e. the $J$ term) is picked in the ket at position $x$, it is matched by one in the bra at $x-e_C$, so that $Z$ and $W$ are polynomials in $s^2$. At $O(s^0)$, no $J$ appears, which means that $Z = (\Tr{P^{2n}})^n + O(s^2)$, and $W=\Tr(XP^{2n-1})=O(s^2)$ by the two facts above. For small $s$, $Z>0$, and the sign of $W$ is fully determined by the $O(s^2)$ contributions that insert a $J$ in a row that already contains an $X$. Only two rows contain an $X$, namely, $X$ in row $0$ and $X^T$ in row $n-1$.

    Inserting the $J$ gives the contributions:
    \begin{align}
        h_{0,k} &= \Tr(XP^T (PP^T)^{k-1}J P^T (PP^T)^{n-k-1})\\
                &= \Tr(XP^{2k-1}J P^{2n-2k-1})\\
        h_{n-1,k} &= \Tr(PX^T (PP^T)^{k-1}PJ^T (PP^T)^{n-k-1})\\
                &= \Tr(X^T P^{2k-1}J^T P^{2n-2k-1}) = -h_{0,k}
    \end{align}
    By symmetry of $P$, cyclicity of the trace, and antisymmetry of $J$. Therefore, $W$ contains a contribution $-h_{0,k}^2$ for each choice of $k$. Every row that contains neither an $X$ nor a $J$ contributes $\Tr(P^{2n})=4^n + 1$. Therefore
    \begin{align}
        W = -s^2(4^n+1)^{n-2}\sum_{k=1}^{n-1}h_{0,k}^2 + O(s^4)
    \end{align}
    To fix $W<0$, all that is required is that a single $h_{0,k}\neq 0$. Note that $XPJ = \mat{-1&0\\0&2}$, such that $h_{0,1}=\Tr(XPJP^{2n-3}) = 2-2^{2n-3} \neq 0$ for $n\geq3$. This means that the difference in \cref{eq:repsum_diff} is positive, which makes the difference in \cref{eq:entropy_diff} positive, which in turn shows \cref{eq:entropy_ineq} for the case $q=4$. By \cref{lem:padding} this immediately proves it for any $q$. 
\end{proof}

One example state from this family sets $s=u=\frac{1}{2}$, which leads to the normalised state 
\begin{align}
    \kpsi = \frac{1}{\sqrt{24}}(4\ket{0000} + 2\ket{1100} + \ket{0110} - \ket{1010} + \ket{0101} + \ket{1001})
\end{align}
This state violates the conjecture with $S_3^{(3)} - S_3^{(4)} \approx 8.2\cdot 10^{-4}$

Furthermore, for the members of the family with $s=u=\epsilon$, we can write at leading order in $\epsilon$:
\begin{align}
    Z &= (\Tr{P^{2n}})^n  + O(\epsilon^2)= (4^n+1)^n + O(\epsilon^2)\\
    W &= -\epsilon^2(4^n+1)^{n-2}\sum_{k=1}^{n-1}(2^{2k-1} - 2^{2n-2k-1})^2 + O(\epsilon^4)
    \intertext{such that (in natural logs)}
    S_n^{(3)} - S_n^{(4)} &= \frac{n\epsilon^4}{(n-1)(4^n+1)^2} \sum_{k=1}^{n-1}(2^{2k-1}-2^{2n-2k-1})^2 + O(\epsilon^6)
\end{align}

\section{Conclusion}
\citet{Gadde2023classification,gadde2024monotonicity} already noted that monotone entropy measures might form the basis for a nonnegative measure of multipartite quantum mutual information. While the conjecture is not true in general, it might still be possible that it holds for certain classes of states, like the stabiliser states studied in this context by \citet{czech2026r}, or certain holographic states \cite{gadde2022new}. If it turns out to hold for certain classes of states, then failures of monotonicity might become useful as a classification tool. 

\begin{acknowledgments}
This work was done as a result of conversations with Fernando Rosas. The first counterexample and subsequent generalisation across $n$ and $q$ were developed in close collaboration with instances of OpenAI's Astra 6.3 model, and Anthropic's Opus 5.5 model, which were also used to review this note. All text was written by the author. 
\end{acknowledgments}

\bibliography{refs}
\end{document}